\documentclass[twocolumn, trackchanges]{aastex701}
\usepackage{amsmath}

\newcommand{\gmrt}{uGMRT}
\newcommand{\vla}{VLA}
\newcommand{\lofar}{LOFAR}
\newcommand{\vlass}{VLASS}
\newcommand{\python}{\texttt{Python}}
\newcommand{\casa}{\textsc{CASA}}

\newcommand{\gps}{cSFGs}

\newcommand{\yarp}{\textsc{YARP}}

\newcommand{\alphanth}{\ifmmode \alpha_\mathrm{nth} \else $\alpha_\mathrm{nth}$\fi}

\newcommand{\hii}{H{\sc ii}}

\newcommand{\fth}{\ifmmode \mathrm{f}_{1 \mathrm{GHz}}^\mathrm{th} \else f$_{1 \mathrm{GHz}}^\mathrm{th}$\fi}
\newcommand{\nuturn}{\ifmmode \nu_\mathrm{t} \else $\nu_\mathrm{t}$\fi}

\newcommand{\sth}{\ifmmode S_{\mathrm{1GHz}}^{\mathrm{th}} \else S$_{\mathrm{1GHz}}^{\mathrm{th}}$\fi}
\newcommand{\snth}{\ifmmode S_{\mathrm{1GHz}}^{\mathrm{nth}} \else S$_{\mathrm{1GHz}}^{\mathrm{nth}}$\fi}
\newcommand{\emcee}{\textsc{emcee}}

\newcommand{\msun}{\ensuremath{\mathrm{M_\odot}}}
\newcommand{\rcsed}[1]{radio-SED{#1}}

\newcommand{\qir}{q$_\mathrm{TIR}$}

\newcommand{\Lya}{Ly~$\alpha$}

\defcitealias{Hunt04}{H04}
\defcitealias{Sebastian19}{SB19}

\begin{document}

\title{Radio and Far-Infrared Properties of Two Green Pea Galaxies: qIR in Local Analogues of High-z Star-Forming Galaxies}

\author[orcid=0000-0003-2722-8841,sname='O. Bait']{Omkar Bait}
\affiliation{National Radio Astronomy Observatory, 520 Edgemont Road, Charlottesville, VA 22903, USA}
\affiliation{The NSF-Simons AI Institute for Cosmic Origins, USA, 201 E. 24th Street, POB 4.102, Austin, Texas 78712-1229}
\email[show]{obait@nrao.edu (CosmicAI Fellow)}  
\author[]{Biny Sebastian}
\affiliation{Space Telescope Science Institute, 3700 San Martin Drive, Baltimore, MD 21218, USA}
\email{}
\author[]{Eric J. Murphy}
\affiliation{National Radio Astronomy Observatory, 520 Edgemont Road, Charlottesville, VA 22903, USA}
\email{}
\author[]{Brian Mason}
\affiliation{National Radio Astronomy Observatory, 520 Edgemont Road, Charlottesville, VA 22903, USA}
\email{}

\begin{abstract}

Green pea galaxies (GPs) are among the closest analogues of the compact star-forming galaxies that reionized the Universe, yet their radio continuum properties remain poorly characterized. Existing studies report a stacked radio deficit and a general radio suppression, but rely on indirect star-formation calibrations and lack a detailed radio spectral decomposition leading to a gap in the physical mechanisms driving this deficit. We present a well-sampled ($0.15-10$~GHz) radio spectral energy distribution (\rcsed{}) of the bright GP J0749+33 ($z=0.273$), built from new \gmrt{} Band-3 ($0.40$~GHz) and Band-5 ($1.25$~GHz) imaging together with \lofar{}, legacy GMRT, \vlass{}, and archival \vla{} C- and X-band observations. A Bayesian thermal/non-thermal decomposition shows the \rcsed{} is well described by a single synchrotron power law with a canonical index, $\alphanth{} = -0.77^{+0.05}_{-0.08}$, and a low thermal fraction ($\lesssim 25\%$ at $1$~GHz; $3\sigma$). We derive an equipartition magnetic field of $\sim60~\mu$G, an order of magnitude above the Milky Way, and a radio-based star-formation rate (SFR $\sim100~M_\odot\,\mathrm{yr^{-1}}$) nearly twice the optical--UV value, indicating that the dust-free radio recovers obscured star formation. Combining the decomposed radio luminosity with a directly measured far-infrared luminosity yields $q_\mathrm{TIR} \approx 2.6$ --- the first direct far-infrared--radio correlation measurement for a green pea --- placing J0749+33 on the local correlation and ruling out both an AGN-powered radio excess and large radio deficit. A second GP, J0926+44, is also star-formation-powered, its flatter spectrum consistent with either a flat synchrotron slope or low-frequency free-free absorption. Our study suggests that in local analogues of reionization-era galaxies with moderate to high-SFR the radio luminosity remains a reliable dust-free SFR tracer.

\end{abstract}


\section{Introduction}
\label{sec: intro}

Green pea galaxies \citep[GPs;][]{cardamone2009, Izotov11, Izotov21a} are compact, low-mass ($M_\star \sim 10^{8.5}-10^{10}\,M_\odot$), metal-poor systems with extreme specific star-formation rates ($\mathrm{sSFR}\sim10^{-8}\,\mathrm{yr^{-1}}$) and very large [\ion{O}{3}] equivalent widths. Their compactness, high ionization, and prevalent \Lya{} \citep[e.g.,][]{Yang16_GP-LyAescape} and even Lyman-continuum (LyC) leakage in some GPs \citep{Izotov16a, Izotov16b, Izotov16c, Flury22a, Wang21} make them the closest ($z\sim0.2-0.3$) analogues of the compact star-forming galaxies (\gps{}) now thought to have driven cosmic reionization \citep[e.g.,][]{Atek24, Saxena24, Simmonds23, Simmonds24}. They are therefore excellent laboratories to study the nature of star-formation (SF) and the source of high ionization typically found in early galaxies \citep[][]{Schaerer16, Izotov21a} using multi-wavelength observations. 

Radio continuum emission provides a dust-free window for studying star-formation related processes. The optically thin spectrum is the sum of thermal free-free emission, which tracks the ionizing-photon rate, and non-thermal synchrotron emission from cosmic-ray electrons (CREs) accelerated in supernova remnants, which critically depends on the galaxy's magnetic field \citep[e.g.,][]{condon1992}. The remarkably tight far-infrared--radio correlation \citep[FIRRC;][]{Helou85, deJong85,yun2002,Bell03} is known to hold for galaxies spanning more than $\sim$5 orders of magnitude in luminosity.  
In normal star-forming galaxies, partial escape of both CREs and UV photons can conspire to keep the FIRRC constant \citep{Helou93}, and CRE escape also explains why non-thermal spectra are flatter than the calorimetric expectation \citep{Lacki10}.
On the other hand, for dusty starbursts, the FIRRC is usually understood in the calorimeter framework particularly for dusty starburst galaxies, in which galaxies retain both their dust-reprocessed UV photons and their CREs until they are re-radiated \citep{Voelk89, Thompson06}. 
Both pictures, however, assume a roughly steady star-formation history. CREs are injected only once the first core-collapse supernovae explode, a few Myr after a burst begins, whereas the dust-reprocessed FIR emission responds almost immediately to the massive stars. As a result, the FIRRC is expected to evolve with the age of the burst. \citet{Bressan02_firrc_starburst} in their time-dependent models show that young starbursts are dominated by thermal emission, with a radio deficit and a flat radio spectrum, whereas post-starbursts show a radio excess and steeper spectra because the synchrotron emission outlasts the FIR. A tight FIRRC also requires synchrotron losses to dominate over inverse-Compton losses, which may not hold in compact starbursts with intense radiation fields \citep{Bressan02_firrc_starburst, Lacki10}. GPs, which are compact and host young bursts with extreme sSFRs, and other local analogues of high-$z$ galaxies, fall in this regime, and existing radio studies indeed suggest that they deviate from the local SFR--radio relations of star-forming galaxies \citep{chakraborti2012, greis2017, Sebastian19, Borkar24-BB-LOFAR}.


\citet{chakraborti2012} obtained the first radio detections of GPs, combining GMRT $617$~MHz imaging with a VLA FIRST stacking analysis, and found the stacked flux to be a factor of $\sim2$ below the star-formation expectation ($f_\mathrm{nth}\approx0.5$). They interpreted this deficit as CR escape from these small galaxies. More recently, \citet[][using \gmrt{}]{Sebastian19} and \citet[][using \lofar{}]{Borkar24-BB-LOFAR} studied larger samples, including lower-mass GPs termed ``blueberries'' \citep{yang2017}, and found them to be radio-underluminous relative to the radio--SFR relation. In contrast, GPs at the higher-SFR end lie on or close to the radio--SFR relation \citep{Borkar24-BB-LOFAR}. These conclusions, however, have several limitations. First, comparing radio and optical SFRs requires an SFR calibration and reliable dust corrections (which depend on an assumed extinction law), both of which are especially uncertain in compact, metal-poor starbursts. Second, these studies relied on stacked or single-band radio flux densities rather than a multi-frequency spectral decomposition and thus could not make conclusions on the thermal/non-thermal fraction and CRE spectrum. In this work, we address these limitations by combining multi-frequency radio observations with FIR measurements of GPs which allows us to directly study the FIRRC and to decompose the thermal and non-thermal emission and identify any spectral curvatures.

X-ray studies of GPs moreover have shown hints of unusual properties. \citet{Svoboda19} obtained the first X-ray detections of GPs and found two of their three targets, including J0749+33 (which we study here), to be over-luminous in X-rays.  Together with other X-ray studies of GPs it raises the possibility of a hidden active galactic nucleus (AGN) in GPs \citep{Svoboda19,Boorman25, Singha25} or a population of high-mass X-ray binaries (HXMBs) and ultraluminous X-ray sources (ULXs) expected in low-metallicity, high-sSFR starbursts \citep{Lehmer24,Liu24}. For J0749+33 in particular, the source of X-ray emission remains unsettled. \citet{Kawamuro19} find a lack of any significant hard X-ray emission and suggest either it is powered by star-formation or an heavily obscured AGN due to it observed mid-IR excess. This further motivates our combined radio and FIR study of GPs with FIR detections and deep radio continuum observations to study the radio-FIR relation and deviations from a pure SF origin. 

In this Letter, we present new \gmrt{} Band-3 ($0.40$~GHz) and Band-5 ($1.25$~GHz) radio continuum (RC) observations for two GPs: J0749+33 and J0926+44 together with archival FIR observations covering the peak of the dust emission. Combined with \lofar{}, legacy GMRT, \vlass{}, and archival \vla{} C- and X-band observations, yields a densely sampled $0.15-10$~GHz radio SED. We (i) perform a Bayesian thermal/non-thermal decomposition and test physically motivated aging models against a single power law; (ii) present the first direct FIRRC ($q_\mathrm{IR}$) measurement for a green pea, using far-infrared photometry to \emph{measure} $L_\mathrm{IR}$ and (iii) derive an equipartition magnetic field from the \emph{measured} synchrotron index, an estimate previously based on an assumed non-thermal spectral index. Together these test whether this bright GP is a star-formation-powered radio calorimeter or an AGN-contaminated/CR-leaky source. 

Throughout we assume a flat $\Lambda$CDM cosmology with $H_0=70~\mathrm{km\,s^{-1}\,Mpc^{-1}}$ and $\Omega_m=0.3$, and quote spectral indices with the convention $S_\nu\propto\nu^{\alpha}$.

\section{Sample Selection}
\label{sec: sample}
Our two target green pea galaxies, J0749+33 and J0926+44, are drawn from the parent
sample of 80 spectroscopically confirmed GPs at $z\sim0.3$ \citep{cardamone2009}. These
are low-mass systems ($M_\star\sim10^{8.5}-10^{10}$~\msun{}) with SFRs of
$\sim10-60~\msun{}\,\mathrm{yr^{-1}}$. From this parent sample we selected a sub-sample of
$12$ GPs for radio follow-up with the \gmrt{} in Band-3 ($250-500$~MHz) Band-5 ($1.25$~GHz; Proposal ID: 38\_010,
PI: Sebastian), chosen to span the stellar-mass range of the parent population uniformly. In this work we focus on the two GPs from this sub-sample that also have high-resolution
far-infrared (FIR) photometry sampling the peak of the dust emission, which allows us to
measure the FIRRC directly. J0749+33 is the highest-SFR GP in the \citet{cardamone2009}
sample ($\mathrm{SFR}\sim60-120~\msun{}\,\mathrm{yr^{-1}}$) and, with its well-sampled
radio SED, serves as our benchmark extreme star-forming source. J0926+44, a more
moderately star-forming GP ($\mathrm{SFR}\sim15~\msun{}\,\mathrm{yr^{-1}}$), provides a
comparison at the lower-SFR end. Together they let us characterize the radio SED and the
FIRRC of an extreme and a moderately star-forming green pea. The full sample of $12$ GPs,
based on the \gmrt{} data alone, will be presented in a forthcoming paper.
Table \ref{table: sample} lists the basic properties of the two GPs studied here.

\begin{table*}
\centering
\caption{The GP sample and basic physical properties. Coordinates are from SDSS; SFRs and stellar masses are derived from the ancillary UV--optical--IR data (Section \ref{sec: ancillary uvoir}).}
\label{table: sample}
\renewcommand{\arraystretch}{1.3}
\begin{tabular}{lccccc}
\hline
Source & R.A. (J2000) & Decl. (J2000) & $z$ & $\log(M_\star/M_\odot)$ & SFR ($M_\odot\,\mathrm{yr^{-1}}$) \\
\hline \hline
J0749+33 & $07{:}49{:}36.77$ & $+33{:}37{:}16.4$ & $0.2733$ & $9.85$ & $58.8\pm2.6$ \\
J0926+44 & $09{:}26{:}00.40$ & $+44{:}27{:}36.2$ & $0.1807$ & $9.08$ & $14.4\pm0.9$ \\
\hline
\end{tabular}
\end{table*}

\subsection{\gmrt{} Band-3 and Band-5 Observations and Data Reduction}
\label{sec: gmrt data}
We observed the two green peas with the upgraded Giant Metrewave Radio Telescope \citep[\gmrt{};][]{gupta17} in Band-3 ($250-500$~MHz) and Band-5 ($1060-1460$~MHz) between June and August $2020$. For each source in Band-5 we used a total bandwidth of $400$~MHz split into $2048$ channels following \citet{Sebastian19, Bait26}. After an initial setup, we bracketed each target with scans of the phase calibrator and observed a standard flux-density/bandpass calibrator once per session. The details on the \gmrt{} observations is provided in Table \ref{table: obs_log}.

The Band-5 data were reduced with the \yarp{}\footnote{\url{https://github.com/omkarbait/yarp/}} package, a set of high-level \python{} recipes for flagging, calibration, and imaging built on standard \casa{} tasks \citep{Bait26}. Using \yarp{} with \casa{} v6.5.5 \citep{CASA} we followed the same custom Band-5 continuum workflow as described in \citet{Bait26}. Briefly, the raw visibilities first underwent a round of flagging with the \casa{} task \textsc{tfcrop}, with non-working antennas flagged manually. The data then went through three to five rounds of calibration (flux, phase, and bandpass) interleaved with flagging (using a combination of \textsc{tfcrop}, \textsc{rflag}, and \textsc{clip}); the calibrated calibrators and target were then inspected for residual radio-frequency interference, which was flagged. We extracted the calibrated target and self-calibrated it, with each cycle comprising three rounds of phase-only and one round of amplitude-and-phase self-calibration; residual (data$-$model) visibilities were flagged with \textsc{rflag} between cycles where necessary. Imaging used the multi-term multi-frequency synthesis (\textsc{mtmfs}) algorithm \citep{Rau11} with \textsc{nterms}$\,=2$ and a \textsc{robust} value of $0.5$. The Band-3 data were reduced using \textsc{CAPTURE} pipeline \citep{Kale21_CAPTURE} in \casa{} v6.7.6, which performs a similar flagging, flux and bandpass calibration. Each target also underwent through four rounds of phase-only self-calibration followed by a few rounds of amplitude-and-phase self-calibration. Images were made with \textsc{mtmfs} (\textsc{nterms}$\,=2$), $w$-projection, and Briggs \textsc{robust}$\,=0$ weighting. Flux densities and their uncertainties were measured with a two-dimensional Gaussian fit using the \casa{} task \textsc{imfit}. The resulting Band-3 and Band-5 flux densities are listed in Table \ref{table: fluxes J0749 J0926}. 

\begin{table*}
\centering
\caption{Summary of the new \gmrt{} Band-3 and Band-5 observations.}
\label{table: obs_log}
\renewcommand{\arraystretch}{1.3}
\setlength{\tabcolsep}{4pt}
\small
\begin{tabular}{llcccccccc}
\hline
Target & Band & Obs.\ date & $\nu_\mathrm{obs}$ & Bandwidth & Flux calibrator(s) & Phase calibrator(s) & $t_\mathrm{on}$ & Beam, PA & rms \\
       &      &            & (MHz)              & (MHz)     &                             &                     & (min)           & ($\arcsec\times\arcsec$, $^\circ$) & ($\mu$Jy\,beam$^{-1}$) \\
\hline \hline
J0749+33 & Band-3 & 2020 May 26 & $402$  & $200$ & 3C\,48, 3C\,286  & 0735+331           & $60.1$  & $6.87\times5.27$, $64$ & $95$ \\
         & Band-5 & 2020 Jun 09 & $1252$ & $400$ & 3C\,147          & 0741+312, 0842+185 & $120.7$ & $2.38\times2.05$, $66$ & $18$ \\
\hline
J0926+44 & Band-3 & 2020 May 30 & $402$  & $200$ & 3C\,147, 3C\,286 & 0735+331           & $90.6$  & $8.15\times5.20$, $68$ & $38$ \\
         & Band-5 & 2020 Jun 15 & $1252$ & $400$ & 3C\,147, 3C\,286 & 0834+555, 0842+185 & $121.1$ & $2.58\times1.94$, $-5$ & $16$ \\
\hline
\end{tabular}

\vspace{2pt}
\begin{minipage}{0.92\textwidth}
\small Notes. The total bandwidth at Band-3 and Band-5 are each split into $2048$ channels. $t_\mathrm{on}$ is the total on-source time. Flux calibrator was also used for bandpass calibration. Beam is the restoring beam (FWHM major $\times$ minor axis, and position angle) of the final full-resolution image.
\end{minipage}
\end{table*}

\subsection{Ancillary RC Data}
\label{sec: ancillary radio}
To construct a broad-band radio SED we complement our new \gmrt{} observations with archival and survey radio data spanning $0.15 - 10$~GHz in the observed frame. At low frequencies we use \lofar{} LoTSS ($0.15$~GHz) \citep{Shimwell22_LoTSS-DR2} and legacy GMRT $610$~MHz flux density from \citet{chakraborti2012}. At high frequencies we use the Very Large Array Sky Survey \citep[\vlass{}; $3$~GHz;][]{Lacy20_VLASS} together with archival  NRAO\footnote{The National Radio Astronomy Observatory is a facility of the National Science Foundation operated under cooperative agreement by Associated Universities, Inc.} \vla{} C-band ($6$~GHz) and X-band ($10$~GHz) observations (Project Code: 21B-136; PI: Borkar). Note that the sources are quite faint to be detected in the NRAO VLA Sky Survey \citep[NVSS][]{NVSS_Condon}. Flux densities are measured following the same procedure as for the Band-5 data; for non-detections we quote $3\sigma$ upper limits. For all subsequent \rcsed{} analysis we add a calibration uncertainty in quadrature with the map noise: $10\%$ for the low-frequency interferometric data ($\le 1.4$~GHz) and $5\%$ for \vlass{} and the \vla{} data \citep{Bait26}. The radio flux densities for J0749+33 and J0926+44 are summarized in Table \ref{table: fluxes J0749 J0926}.

\begin{table}
\centering
\caption{Radio and FIR flux densities of the two sources.}
\label{table: fluxes J0749 J0926}
\renewcommand{\arraystretch}{1.25}
\begin{tabular}{lcc}
\hline
Band & J0749+33 & J0926+44 \\
\hline\hline
\multicolumn{3}{l}{\textit{Radio continuum} ($\mu$Jy)} \\
\lofar{} ($0.15$~GHz)        & $3105\pm366$  & $623\pm158$ \\
\gmrt{} ($0.40$~GHz)         & $1207\pm154$  & $455\pm71$ \\
GMRT ($0.617$~GHz)           & $1113\pm110$  & \nodata \\
\gmrt{} ($1.25$~GHz)         & $747\pm38$    & $233\pm33$ \\
\vla{} ($1.4$~GHz)     & \nodata       & $242\pm42^{a}$ \\
\vlass{} ($3.0$~GHz)   & $<351$        & $<350$ \\
\vla{} ($6.0$~GHz)     & $220\pm6^{b}$     & \nodata \\
\vla{} ($10.0$~GHz)    & $142\pm10^{b}$    & \nodata \\
\hline 
\multicolumn{3}{l}{\textit{Far-infrared} (mJy)} \\
MIPS ($70~\micron$)    & $111.6\pm11.5$ & $21.0$ \\
MIPS ($160~\micron$)   & $46.1\pm34.7$  & \nodata \\
\hline
\end{tabular}

\hbox{\textbf{References.} LOFAR data is taken from the LoTSS survey, } \hbox{\citealt{Shimwell22_LoTSS-DR2};}
\hbox{\vlass{}, \citet{Lacy20_VLASS}} 
\hbox{$^{a}$\vla{} $1.4$~GHz \citep{BasuZych07}.}
\hbox{$^{b}$Flux densities taken from \citep{Borkar24-BB-LOFAR}.}
\hbox{FIR (\textit{Spitzer}/MIPS): J0749+33 \citep{Laag10};}
\hbox{J0926+44 \citep{BasuZych07}. Limits are $3\sigma$.}
\end{table}

\subsection{Ancilliary FIR Data}
\label{sec: ancillary uvoir}
To place our targets on the FIRRC we require an infrared luminosity measured
directly from photometry that samples the rest-frame dust peak ($\sim60-100~\micron$). For J0749+33 we adopt the
\textit{Spitzer}/MIPS $70$ and $160~\micron$ flux densities
from \citet{Laag10}; at $z=0.273$ these correspond to rest-frame $\sim 55$ and $\sim 126~\micron$
and thus bracket the peak. \citet{Laag10} derive a total infrared luminosity
$\log(L_\mathrm{IR}/L_\odot)=11.7$ ($8-1000~\micron$) for this source from the full
MIPS spectral energy distribution (a value also adopted by \citet{Kawamuro19}),
which we use directly in the FIRRC analysis (Section \ref{sec: irrc}). For J0926+44 we
adopt the \textit{Spitzer}/MIPS photometry and infrared luminosity from \citet{BasuZych07}. We also search for archival \textit{Herschel}/PACS $70$ and $100~\micron$ flux densities from the \textit{Herschel}/PACS Point Source Catalogue \citep{Marton17} which are fully consistent with the \textit{Spitzer}/MIPS $70~\micron$ measurement from \citet{BasuZych07}. Throughout,
$L_\mathrm{IR}$ denotes the $8-1000~\micron$ luminosity and
$q_\mathrm{TIR}=\log\!\left[(L_\mathrm{IR}/3.75\times10^{12}\,\mathrm{Hz})/L_{1.4}\right]$ \citep{Helou85, Delhaize17}.
\section{Results}

\subsection{Bayesian \rcsed{} modelling}
\label{sec: radio-sed modelling}

Among the two GPs in our sample, J0749+33 has the densest frequency coverage, with detections spanning $0.15 - 10$~GHz in the observed frame (Table \ref{table: fluxes J0749 J0926}). This frequency coverage is broad enough to separate the thermal free-free and non-thermal synchrotron contributions and to test whether the synchrotron spectrum departs from a single power law. We perform a Bayesian modeling of the \rcsed{} and investigate any deviations from a single power law in this section. 

\subsubsection{Radio-SED decomposition and fitting}
\label{sec: sed models}

We model the observed radio SED as the sum of an optically thin thermal free-free component and a non-thermal synchrotron component (an SFG-thin \rcsed{}; see e.g., \citealt{Bait26}),
\begin{equation}\label{eq: simple sed model}
S_\nu = \sth{}\left(\frac{\nu}{\nu_\circ}\right)^{-0.1} + \snth{}\left(\frac{\nu}{\nu_\circ}\right)^{\alphanth{}},
\end{equation}
where $\nu$ is the observed frequency, $\nu_\circ$ is a reference frequency fixed to $1$~GHz, \sth{} and \snth{} are the thermal and non-thermal flux densities at $\nu_\circ$, and \alphanth{} is the non-thermal spectral index. The thermal term has the canonical spectral index $-0.1$. We define the thermal fraction at $1$~GHz as $\fth{} = S_{1\mathrm{GHz}}^{\mathrm{th}}/S_{1\mathrm{GHz}}$. We focus on this thermal and a single synchrotron power-law decomposition (Equation \ref{eq: simple sed model}) which we refer as our fiducial model; a formal comparison against cosmic-ray aging models and an agnostic broken power law \citep[following][]{klein2018} is presented in Appendix \ref{app: sed fitting}.

We constrain the parameters with Markov Chain Monte Carlo sampling via the \emcee{} package \citep{Foreman-Mackey13}, treating the \vlass{} non-detection as an upper limit through the mixed likelihood of \citet{Sawicki12} (Appendix \ref{app: sed fitting}). Because the SFRs reported for GPs are large and uncertain (ranging from $\simeq59~M_\odot\,\mathrm{yr^{-1}}$ from the optical--UV SED to the X-ray/mid-IR estimate of $123\pm51~M_\odot\,\mathrm{yr^{-1}}$ for J0749+33; \citealt{cardamone2009,Kawamuro19}), we adopt \emph{flat (uniform) priors} on all three parameters --- \sth{}, \snth{}, and \alphanth{}. This also allows us to constrain the thermal/non-thermal component using the radio data alone. We use the SFR-based free-free calibration of \citet{Murphy11} to translate the fitted thermal flux density (and its upper limit) into a thermal star-formation rate (Section \ref{sec: J0749 sed}). As a robustness check we also present a fit with a Gaussian prior on \sth{} centered on the \citet{Kawamuro19} unobscured SFR ($123\pm51~M_\odot\,\mathrm{yr^{-1}}$); and only constrain the \snth{} and \alphanth{}.

\subsubsection{J0749+33: a single synchrotron power law with no evidence for a spectral break}
\label{sec: J0749 sed}
\begin{figure}
\centering
\includegraphics[width=\columnwidth]{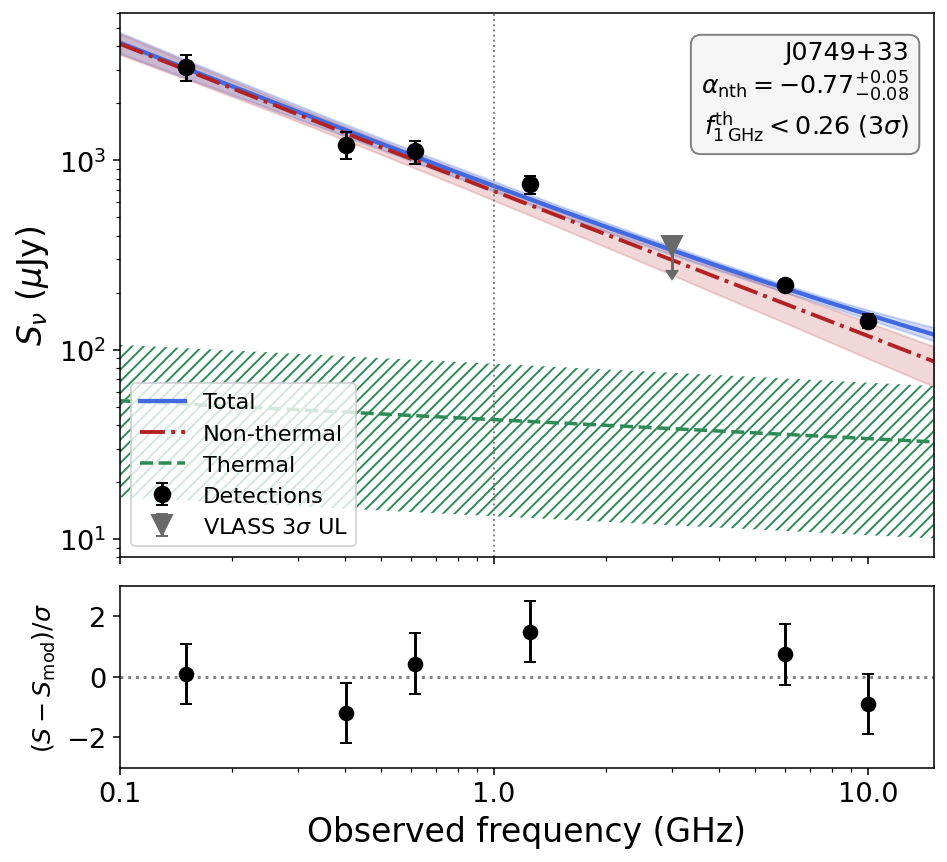}
\caption{Radio SED of J0749+33 ($z=0.273$) with the SFG-thin decomposition (flat priors). Black circles are detections and the downward triangle is the $3\sigma$ \vlass{} upper limit. The blue curve and shaded band show the total model (median and $16-84$ percentile); the red dash-dotted curve shows the non-thermal synchrotron component; and the green dashed curve with hatched band shows the thermal free-free component ($16-84$ percentile; the thermal term is constrained only as an upper limit). The lower panel shows the residuals normalized by the measurement uncertainties.}
\label{fig: J0749 radio-sed}
\end{figure}

\begin{figure}
\centering
\includegraphics[width=\columnwidth]{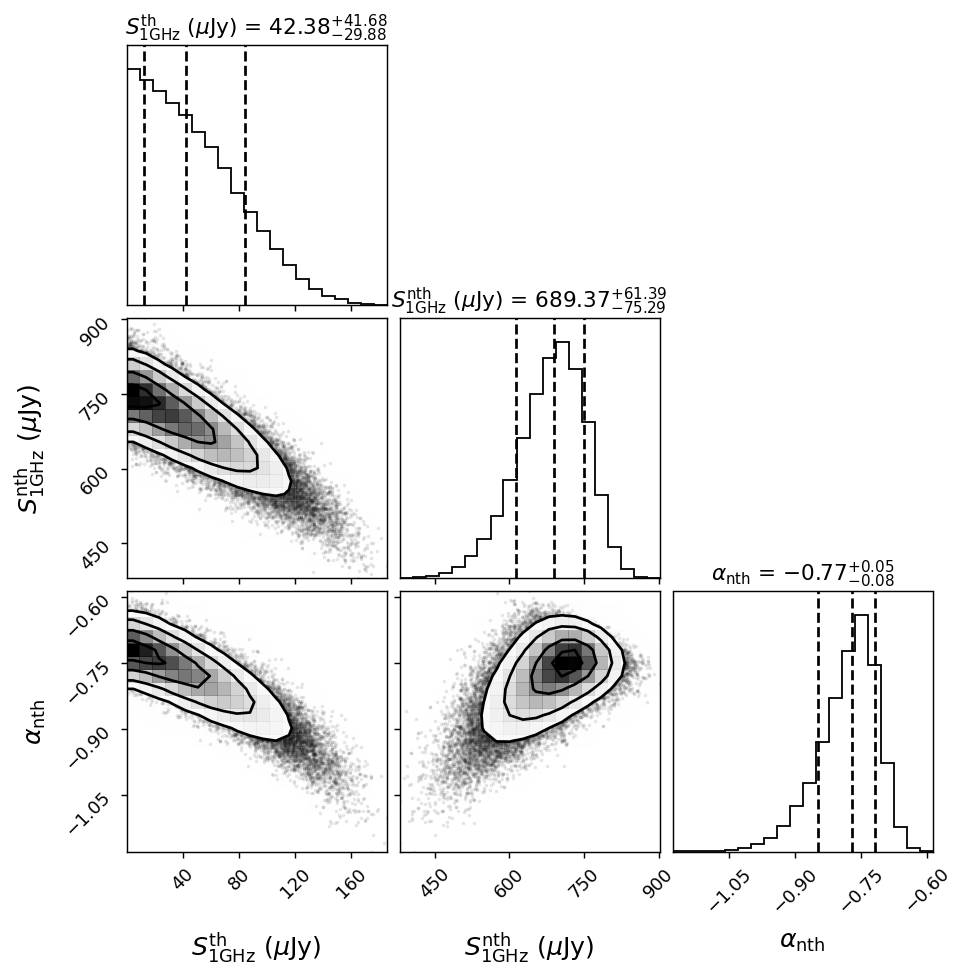}
\caption{Posterior distribution for the SFG-thin model of J0749+33 (Equation \ref{eq: simple sed model}) with flat (uniform) priors on \sth{}, \snth{}, and \alphanth{}. Contours and dashed lines mark the $16$th, $50$th, and $84$th percentiles. The non-thermal index is well constrained ($-0.77^{+0.05}_{-0.08}$) and the thermal amplitude is consistent with zero (only a $3\sigma$ upper limit, $\sth{}<160~\mu$Jy); the only notable covariance is the expected mild \sth{}--\snth{} anticorrelation.}
\label{fig: J0749 corner}
\end{figure}

We perform a thermal/non-thermal radio spectral decomposition and test if the synchrotron component requires any curvature beyond a single power law. With flat priors on all three parameters, the SFG-thin model (Figure \ref{fig: J0749 radio-sed}) yields a non-thermal index $\alphanth{} = -0.77^{+0.05}_{-0.08}$ --- typical of the canonical star-forming value \citep{tabatabaei2017} --- and a non-thermal amplitude $\snth{} = 689^{+61}_{-75}~\mu$Jy at $1$~GHz. The thermal free-free component is not individually constrained due to the dominance of non-thermal emission, see Figure \ref{fig: J0749 corner} for the posterior distributions. To be conservative we place a $3\sigma$ upper limit $\sth{} < 160~\mu$Jy, i.e. a thermal fraction $\fth{} < 0.26$ ($3\sigma$; median $\approx0.06$) at $1$~GHz. Figure \ref{fig: J0749 corner} shows the posterior; \alphanth{} and \snth{} are well constrained and the only notable covariance is the expected mild \sth{}--\snth{} anticorrelation. The non-thermal parameters are insensitive to the choice of prior: adopting instead a Gaussian \sth{} prior from the \citet{Kawamuro19} unobscured SFR returns $\snth{} = 659^{+70}_{-77}$, $\alphanth{} = -0.80^{+0.06}_{-0.08}$, consistent within the uncertainties, with the thermal flux pulled down to $\sth{}\approx62~\mu$Jy .

We adopt this single synchrotron power law of index $\alphanth{} \approx -0.77$ across the full $0.15-10$~GHz baseline as the fiducial description of J0749+33 to make a comparison against cosmic-ray aging and broken-power-law models. Our Bayesian model comparison suggests no spectral break is required, independent of whether the thermal term is free or fixed which is presented in Appendix \ref{app: sed fitting}. Figure \ref{fig: J0749 radio-sed} shows the observed SED with the fitted SFG-thin model and its thermal and non-thermal components. This improved the single power-law fit (without a thermal/non-thermal decomposition) of \citet{Borkar24-BB-LOFAR}, who found a total $\alpha=-0.68$.

Translating the decomposed luminosities through the \citet{Murphy11} SFR calibrations, the non-thermal emission corresponds to a star-formation rate $\mathrm{SFR_{nth}}\approx100~M_\odot\,\mathrm{yr^{-1}}$, while the thermal term sets a $3\sigma$ upper limit $\mathrm{SFR_{th}}<138~M_\odot\,\mathrm{yr^{-1}}$. The non-thermal luminosity implies a core-collapse supernova rate $\nu_\mathrm{SN}\approx1.2~\mathrm{yr^{-1}}$ \citep{condon1992}, roughly $50\times$ the Milky Way rate. The rest-frame $1.4$~GHz luminosity from the fiducial model is $L_{1.4}=1.3\times10^{23}~\mathrm{W\,Hz^{-1}}$, which we use for the FIRRC in Section \ref{sec: irrc}. Notably, this radio (synchrotron) SFR is nearly twice the optical--UV SED value ($\simeq59~M_\odot\,\mathrm{yr^{-1}}$) and agrees with the total SFR estimate of \citet[][$123\pm51~M_\odot\,\mathrm{yr^{-1}}$]{Kawamuro19} and thus consistent with the soft X-ray emission as suggested by \citet{Kawamuro19}.

\subsubsection{Equipartition magnetic field}
\label{sec: bfield}
Because our decomposition constrains both the non-thermal amplitude and index, we can estimate the magnetic field of J0749+33 directly from the synchrotron spectrum, rather than assuming a spectral shape as in \citet{chakraborti2012}. Adopting the revised equipartition (minimum-energy) formalism of \citet{beck2005} with the measured $\alphanth{} = -0.77$, the decomposed non-thermal flux density, a proton-to-electron number ratio $K_0 = 100$, and a source diameter of $3$~kpc (consistent with the compact, radio-unresolved morphology; the $0.6\arcsec$ \vla{} X-band beam corresponds to $\approx2.5$~kpc at $z=0.273$), we obtain a total equipartition field of $B_\mathrm{eq} \approx 60~\mu$G. The estimate is robust to the assumed synchrotron index ($B_\mathrm{eq}$ changes by $<3\%$ over $\alphanth{} = -0.77$ to $-0.88$) and depends only weakly on the adopted geometry ($B_\mathrm{eq} \approx 40-80~\mu$G for source diameters of $5-2$~kpc) and on $K_0$ ($\approx 20-60~\mu$G for $K_0 = 1-100$). This field is an order of magnitude larger than that of the Milky Way and is consistent with, but now independent of, the $\sim50~\mu$G value inferred by \citet{chakraborti2012} from a single low-frequency detection and an assumed index. Such a strong field implies short synchrotron cooling times for the GHz-emitting electrons.

\subsubsection{J0926+44: a flatter spectrum consistent with free-free absorption}
\label{sec: J0926 sed}

For J0926+44 five radio measurements are available: \lofar{} ($0.15$~GHz), our \gmrt{} Band-3 ($0.40$~GHz) and Band-5 ($1.25$~GHz), the archival \vla{} $1.4$~GHz flux of \citet{BasuZych07}, and a $3\sigma$ \vlass{} upper limit at $3$~GHz (Table \ref{table: fluxes J0749 J0926}). The spectrum is markedly flatter than that of J0749+33 and flattens toward low frequencies: the two-point index is $\alpha\approx-0.3$ between \lofar{} and Band-3, steepening to $\alpha\approx-0.6$ between Band-3 and Band-5. We fit this source with the same SFG-thin model and, in addition, a free-free absorption (FFA) model. The optically thin SFG-thin model (Equation \ref{eq: simple sed model}) returns a flat non-thermal index, $\alphanth{} = -0.53\pm0.13$, with $\snth{} = 225\pm31~\mu$Jy and $\fth{}\approx0.15$. A flat non-thermal index (\alphanth{}~$\approx-0.5$) can arise when the synchrotron emission is dominated by young supernova remnants, whose freshly accelerated cosmic-ray electrons have not yet aged (steepened) through synchrotron and inverse-Compton losses; this is close to the mean index of individual SNRs \citep{Green19} and is seen in some compact, young starbursts \citep{Hunt05}.

\begin{figure}
\centering
\includegraphics[width=\columnwidth]{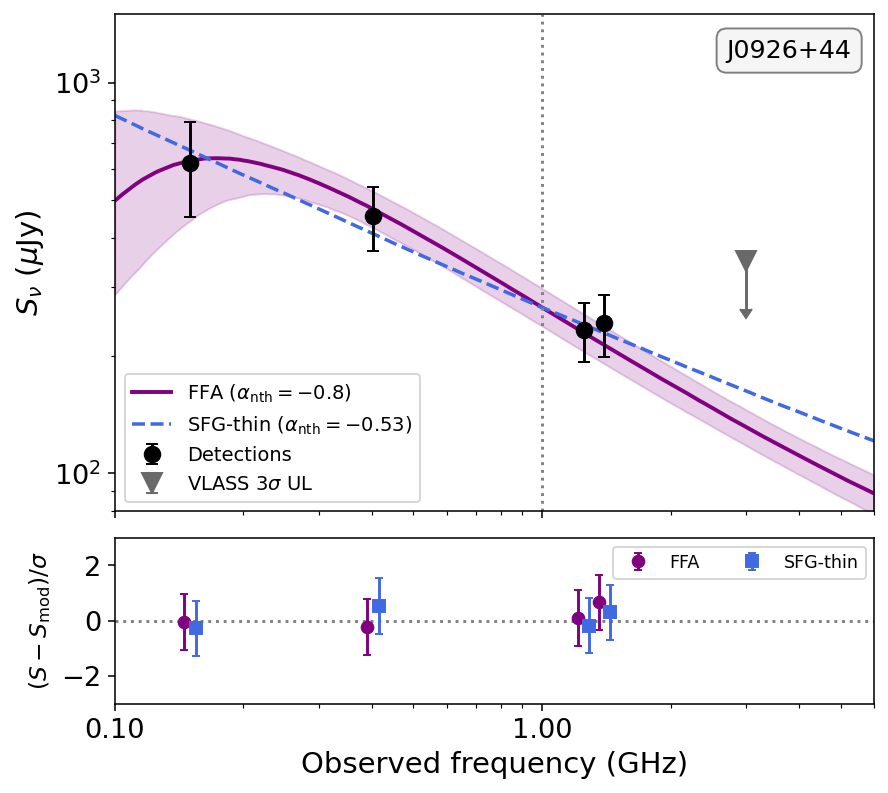}
\caption{Radio SED of J0926+44 ($z=0.181$). Black circles are detections and the downward triangle the $3\sigma$ \vlass{} upper limit. The purple curve and band show the free-free absorption model (a canonical $\alphanth{} = -0.8$ synchrotron with a turnover at $\nuturn{}\approx0.16$~GHz); the blue dashed curve shows the optically thin SFG-thin fit ($\alphanth{} = -0.53$). The lower panel shows the residuals normalized by the measurement uncertainties for both models (FFA, circles; SFG-thin, squares; offset slightly in frequency for clarity). The two are statistically indistinguishable ($\Delta$AIC$\,\approx0.4$) with the present data.}
\label{fig: J0926 sed}
\end{figure}

Alternatively, the thermal and non-thermal emission could be flattened due to the effect of FFA at low-frequencies \citep[e.g.,][]{Clemens08, Galvin18}. Assuming a canonical $\alphanth{} = -0.8$ synchrotron \citep{Galvin18}, we find that a FFA model reproduces the low-frequency flattening with a turnover at $\approx0.16$~GHz~GHz (emission measure $\mathrm{EM}\sim7\times10^{4}~\mathrm{pc\,cm^{-6}}$), recovering intrinsic amplitudes $\snth{} = 229\pm34~\mu$Jy and $\sth{} = 40\pm12~\mu$Jy ($\fth{}\approx0.15$). Following \citet{Hunt04}, combining this emission measure with the intrinsic thermal flux ($\mathrm{EM} = n_e^2\,l$, with the thermal brightness setting the angular size) constrains the ionized medium to a diameter $l\sim1.7$~kpc and a mean electron density $n_e\sim6~\mathrm{cm^{-3}}$ (for $T_e=10^4$~K). This points to a relatively diffuse, galaxy-scale ionized medium, rather than the parsec-scale, ultra-dense \hii{} regions ($n_e\gtrsim10^{3}~\mathrm{cm^{-3}}$, $\mathrm{EM}\sim10^{7}~\mathrm{pc\,cm^{-6}}$) inferred for more extreme metal-poor dwarfs such as in SBS\,0335$-$052 \citep{Hunt04} and other sources \citep{Bait26}, consistent with J0926+44's comparatively low turnover frequency. The two models describe the data equally well ($\Delta\mathrm{AIC}\approx0.4$); with only four detections we cannot distinguish a genuinely flat synchrotron spectrum from a canonical synchrotron with low-frequency FFA (Figure \ref{fig: J0926 sed}; the FFA posterior is shown in Figure \ref{fig: J0926 corner}).

The intrinsic decompositions imply a consistent thermal and non-thermal star-formation rates, $\mathrm{SFR_{th}}\approx\mathrm{SFR_{nth}}\approx14~M_\odot\,\mathrm{yr^{-1}}$, in agreement with the optical--UV value \citep{cardamone2009} and corresponding to a core-collapse supernova rate $\nu_\mathrm{SN}\approx0.15~\mathrm{yr^{-1}}$. The rest-frame $1.4$~GHz luminosity, $L_{1.4} = 1.9\times10^{22}~\mathrm{W\,Hz^{-1}}$, matches the independent measurement of \citet{BasuZych07}.

\subsection{The FIR--radio correlation in GPs}
\label{sec: irrc}
The decomposed radio SED lets us place J0749+33 on the FIRRC using a \emph{directly measured} infrared luminosity, rather than one inferred from the SFR as in previous GP radio studies. We compute the monochromatic rest-frame $1.4$~GHz luminosity from the fiducial SED, $L_{1.4} = 1.25\times10^{23}~\mathrm{W\,Hz^{-1}}$, and combine it with the total infrared luminosity $\log(L_\mathrm{IR}/L_\odot) = 11.7$ obtained from the \textit{Spitzer}/MIPS $70$ and $160~\mu$m photometry (Section \ref{sec: ancillary uvoir}). Adopting $q_\mathrm{TIR} = \log[(L_\mathrm{IR}/3.75\times10^{12}\,\mathrm{Hz})/L_{1.4}]$ \citep{Helou85}, we find
$
q_\mathrm{TIR}(\mathrm{J0749{+}33}) \approx 2.6,
$
the derived properties of both sources are summarized in Table \ref{table: derived}. This is the first direct FIRRC measurement for a green pea galaxy, and it places J0749+33 squarely on the local correlation \citep[$q = 2.64\pm0.26$;][]{Bell03}. In other words, the benchmark bright GP is neither radio-excess (as an AGN-dominated source would be) nor radio-deficient: it is a normal star-forming galaxy. 


J0926+44 supports the same picture, albeit without a direct $q_\mathrm{IR}$. As shown in Section \ref{sec: J0926 sed}, its radio emission is star-formation-powered, with $L_{1.4} = 2.0\times10^{22}~\mathrm{W\,Hz^{-1}}$; \citet{BasuZych07} place this source, from its $70~\mu$m detection, on the radio--FIR correlation of normal star-forming galaxies. For both targets, then, the radio emission is consistent with a star-formation origin.

\begin{table}
\centering
\caption{Physical properties derived from the radio-SED modelling and the far-infrared data. For J0749+33 we quote the flat-prior SFG-thin fit; \sth{} and \fth{} are $3\sigma$ upper limits. For J0926+44 we quote the SFG-thin fit, with the free-free absorption (FFA) model values in parentheses (Section \ref{sec: J0926 sed}).}
\label{table: derived}
\renewcommand{\arraystretch}{1.3}
\begin{tabular}{lcc}
\hline
Quantity & J0749+33 & J0926+44 \\
\hline\hline
$\alphanth{}$                        & $-0.77^{+0.05}_{-0.08}$ & $-0.53\pm0.13$ ($-0.8$ fix) \\
$\sth{}$ ($\mu$Jy)                   & $<160$\,($3\sigma$)     & $40\pm12$ ($40\pm12$) \\
$\snth{}$ ($\mu$Jy)                  & $689^{+61}_{-75}$       & $225\pm31$ ($229\pm34$) \\
$\fth{}$ ($1$~GHz)                   & $<0.26$\,($3\sigma$)    & $0.15\pm0.05$ ($0.15\pm0.05$) \\
$\nuturn{}$ (GHz)                    & \nodata                 & \nodata ($0.16\pm0.06$) \\
$L_{1.4}$ (W\,Hz$^{-1}$)             & $1.25\times10^{23}$     & $1.9\times10^{22}$ \\
$\mathrm{SFR_{nth}}$ ($M_\odot\,\mathrm{yr^{-1}}$) & $101\pm9$ & $\approx13$ ($\approx14$) \\
$\nu_\mathrm{SN}$ (yr$^{-1}$)        & $1.17\pm0.11$           & $0.15$ ($0.16$) \\
$B_\mathrm{eq}$ ($\mu$G)             & $\approx60$             & \nodata \\
$\log(L_\mathrm{IR}/L_\odot)$        & $11.7$                  & \nodata \\
$q_\mathrm{TIR}$                     & $\approx 2.6$            & \nodata \\

\hline
\end{tabular}

\hbox{Notes.\ Parenthetical values for J0926+44 are the FFA model}
\hbox{(canonical $\alphanth{}=-0.8$ with a turnover \nuturn{}); \sth{}, \snth{}}
\hbox{are intrinsic (unabsorbed) amplitudes. $L_\mathrm{IR}$ ($8-1000~\micron$)}
\hbox{for J0749+33 is from \citet{Laag10}. J0926+44 has}
\hbox{no total-$L_\mathrm{IR}$ measurement.}
\end{table}

\section{Discussion}
\label{sec: discussion placeholder}
\label{sec: calorimeter}

Previous radio continuum studies on GPs suggest a radio deficit when comparing their stacked radio luminosity to that expected from SFRs based on optical emission lines \citep{chakraborti2012}, which becomes stronger for fainter GPs \citep{Sebastian19, Borkar24-BB-LOFAR}, thus suggesting a diversity in the radio--SFR properties of GPs. Due to the lack of FIR data, the effect of such deviations on the FIRRC of GPs is still not known. Various effects expected in compact starbursts can change the \qir{} ratio. For example, in a leaky-box model CREs can escape before radiating their energy, particularly from galaxies with small scale heights \citep{Helou93}; unless it is compensated by a similar escape of UV photons, this leads to a higher \qir{}, as observed in some irregular galaxies \citep{Cannon05, Cannon06, murphy2008}. 
Additional energy-loss terms expected in starburst galaxies with a dense ISM (conditions expected in GPs), arising from ionization and bremsstrahlung, can suppress the synchrotron emission at GHz frequencies \citep{Murphy09-highz-radio, Lacki10} and place GPs off the local FIRRC. 

Finally, the FIRRC is expected to evolve with the age of the burst: in the time-dependent models of \citet{Bressan02_firrc_starburst}, young starbursts show a radio deficit (high \qir{}) and flat, thermally dominated spectra, whereas post-starbursts show a radio excess (low \qir{}) and steeper spectra, so that \qir{} and \alphanth{} together constrain the evolutionary state of a starburst.

J0749+33, one of the highest-SFR GPs, with a directly measured $q_\mathrm{TIR} = 2.6$, lies on the local FIRRC \citep{Bell03, Delhaize17} and thus shows no evidence of a radio deficit. Nor does it show the excess radio emission observed in some LIRGs and ULIRGs \citep{Clemens08, Clemens10, Murphy13} or expected from an AGN contribution. Thus, if an AGN powers the X-ray emission in J0749+33 \citep{Svoboda19}, it must be radio-quiet. 
In the framework of \citet{Bressan02_firrc_starburst}, a normal \qir{} together with a canonical $\alphanth{} \approx -0.8$ indicates that the synchrotron emission of J0749+33 has reached a quasi-steady state, i.e. that its star formation has been sustained for longer than the CRE build-up time (a few tens of Myr), rather than being dominated by a very young burst.

The energy budget of the CREs constrains how J0749+33 achieves this. For $B_\mathrm{eq} \approx 60~\mu$G, electrons radiating at rest-frame 1.4~GHz ($E \approx 1.3$~GeV) have synchrotron lifetimes of $t_\mathrm{syn} \approx 2.5$~Myr \citep[$1.7-4.7$~Myr for $B = 40-80~\mu$G;][]{Murphy09-highz-radio}. The infrared luminosity, confined within a few kpc, gives $U_\mathrm{rad}/U_B \approx 0.6-4$ (for diameters of $5-2$~kpc), so inverse-Compton losses are comparable to or exceed synchrotron losses and shorten the total cooling time to $t_\mathrm{cool} \approx 0.5-1.6$~Myr. In a purely loss-dominated (calorimetric) system, these losses would steepen the synchrotron spectrum by $\Delta\alpha = 0.5$ relative to injection, to $\alpha \approx -1.0$ to $-1.1$ \citep{Pacholczyk1970, Lacki10, klein2018}, steeper than observed. Instead, the measured $\alphanth{} \approx -0.8$ suggests a leaky box in which CRE losses and escape compete \citep{Helou93, Lacki10}. J0749+33 would thus be a partially leaky near-calorimeter, radiating a large fraction, but not all, of its CRE energy before the electrons escape.

J0926+44, the other GP with a lower SFR, shows a much flatter apparent radio spectral index. We show that it is consistent either with a flat \alphanth{}, close to injection, or with a normal $\alphanth{} \approx -0.8$ flattened by FFA. A flat \alphanth{} close to injection is expected both for a young burst whose CREs have not yet cooled \citep{Bressan02_firrc_starburst} and for a galaxy whose CREs escape before they cool at GHz frequencies, since energy-independent escape preserves the injection index; a direct \qir{} measurement and deeper data below GHz are needed to distinguish these cases.

Sources from Low-$z$ Lyman Continuum Survey \citep[LzLCS;][]{Flury22a} and other metal-poor compact starbursts indeed show a large diversity in their radio spectra in the narrow frequency range of $3-6$~GHz \citep{Bait24a}, with the lowest-SFR GPs having very flat \rcsed{}s \citep{Bait26}. The physical picture derived for the high-SFR J0749+33 therefore need not apply to GPs in general, which may differ in the processes shaping their radio emission.

\section{Conclusion}
\label{sec: conclusion}

We have combined new \gmrt{} ($0.4$ GHz \& $1.25$~GHz) observations of two bright green pea galaxies with archival radio and far-infrared data to decompose their radio SEDs and measure, for the first time in a GP, the far-infrared--radio correlation directly. The radio emission of J0749+33 is dominated by synchrotron emission with a spectral index of $\alphanth{} \approx -0.8$ and a strong ($\sim60~\mu$G) magnetic field, and the source lies on the local FIRRC ($q_\mathrm{TIR} \approx 2.6$), showing neither a radio deficit nor an AGN-related excess. Overall this suggests that CRE escape, in addition to radiative (synchrotron and inverse-Compton) losses, shapes its radio spectrum. The flatter spectrum of the lower-SFR J0926+44, consistent with either a young burst or free-free absorption, shows that GPs could show a diverse radio spectrum. Multi-frequency radio and far-infrared observations of a larger GP sample will establish how burst age, CRE escape and energy losses shape the radio emission of these local analogues of reionization-era galaxies. Finally, this will have important implication in detecting and studying the radio properties of high-$z$ compact starburst galaxies using next-generation telescopes such as the SKA \citep{Bait26b-skabook} and ngVLA.  

\begin{acknowledgments}
This work was supported by the National Science Foundation under Cooperative Agreement 2421782 and the Simons Foundation grant MPS-AI-00010515 awarded to the NSF-Simons AI Institute for Cosmic Origins — CosmicAI, https://www.cosmicai.org/. The National Radio Astronomy Observatory is a facility of the National Science Foundation operated under cooperative agreement by Associated Universities, Inc. We thank the staff of the GMRT who have made these observations possible. The GMRT is run by the National Centre for Radio Astrophysics of the Tata Institute of Fundamental Research. The authors acknowledge the use of Generative AI for code development and improving the text. 
\end{acknowledgments}

%
\facilities{uGMRT, VLA, LOFAR, Spitzer}

\software{astropy \citep{astropy13}, \casa{} \citep{CASA}, \yarp{} \citep{Bait26}, CAPTURE \citep{Kale21_CAPTURE}, PyBDSF \citep{Mohan15}, \emcee{} \citep{Foreman-Mackey13}, Matplotlib \citep{Hunter:2007} }


\appendix

\section{Radio-SED aging models, likelihood, and model comparison}
\label{app: sed fitting}

Here we give the functional forms of the curvature models introduced in Section \ref{sec: sed models}, the mixed likelihood used in the fit, and the full model-comparison results summarized there. All curvature models are added to the same optically thin thermal free-free term as in Equation \ref{eq: simple sed model}.

At GHz frequencies the integrated synchrotron spectrum of a star-forming galaxy can depart from a single power law once the CR electrons age through synchrotron and inverse-Compton losses \citep[e.g.,][]{klein2018}. In the closed-box, steady-state \emph{continuous-injection} (CI) scenario, in which the relativistic electrons are confined and continuously replenished, the synchrotron spectrum steepens \emph{smoothly} by $\Delta\alpha = 0.5$ across the loss break \nuturn{},
\begin{equation}\label{eq: curved model}
S_\nu^{\mathrm{nth}} = \snth{}\,\frac{(\nu/\nu_\circ)^{\alphanth{}}}{\left(\nu/\nuturn{}\right)^{0.5} + 1}.
\end{equation}
In an open-box scenario, in which the electrons escape a finite halo by convection, the same asymptotic $\Delta\alpha = 0.5$ steepening develops as a \emph{sharper} break at \nuturn{} \citep[the ``break'' model of][]{klein2018},
\begin{equation}\label{eq: break model}
S_\nu^{\mathrm{nth}} = \snth{}\left(\frac{\nu}{\nu_\circ}\right)^{\alphanth{}-0.5}
\times
\begin{cases}
1 - \left[1 - \sqrt{\nu/\nuturn{}}\,\right]^{g_{\mathrm{inj}}-1}, & \nu \le \nuturn{},\\[4pt]
1, & \nu > \nuturn{},
\end{cases}
\end{equation}
with an injection index $g_{\mathrm{inj}} = 1 - 2\alphanth{}$. Both are physical aging models sharing the same asymptotic $\Delta\alpha = 0.5$; they differ only in how abruptly the transition occurs (smoothly for the closed box, sharply for the open box). Finally, to remain agnostic about the physical origin of any curvature, we also fit a purely phenomenological broken power law in which the synchrotron term follows $\snth{}\,(\nu/\nu_\circ)^{\alpha_\mathrm{lo}}$ below \nuturn{} and steepens to an \emph{arbitrary} $\alpha_\mathrm{hi}$ above it, joined continuously at \nuturn{}. Unlike the CI models, this form does not impose $\Delta\alpha = 0.5$ and therefore provides the most flexible test for a break.

We incorporate the \vlass{} non-detection as an upper limit through the mixed likelihood of \citet{Sawicki12}, which is routinely applied in SED fitting tools such as \textsc{CIGALE} \citep{Boquien19} to properly treat upper limits:
\begin{align}
\ln \mathcal{L}(\theta) =\; &
-\frac{1}{2}\sum_{\nu_{\mathrm{det}}}
\left( \frac{S^{\mathrm{obs}}_{\nu_{\mathrm{det}}} - S^{\mathrm{model}}_{\nu_{\mathrm{det}}}(\theta)}{\sigma_{\nu_{\mathrm{det}}}} \right)^{2} \notag \\
& + \sum_{\nu_{\mathrm{nondet}}} \ln \left\{
\sqrt{\frac{\pi}{2}}\, \sigma_{\nu_{\mathrm{nondet}}}
\left[
1 + \operatorname{erf} \left(
\frac{S^{\mathrm{lim}}_{\nu_{\mathrm{nondet}}} - S^{\mathrm{model}}_{\nu_{\mathrm{nondet}}}(\theta)}{\sqrt{2}\, \sigma_{\nu_{\mathrm{nondet}}}}
\right)
\right]
\right\}.
\end{align}
The free parameters and priors adopted for each fit are listed in Table \ref{table: bayes fitting}.

Table \ref{table: bayes sed comparison} ranks the models using the Akaike and Bayesian information criteria (AIC, BIC), which penalise the additional free parameters of the more flexible models. Here the thermal amplitude is left free (flat prior) in \emph{every} model, consistent with the fiducial fit, so the comparison is fully internally consistent. A single synchrotron power law provides the most parsimonious description of the data: the fixed-index power law ($\alphanth{} = -0.8$) has the lowest AIC, and the free-index fiducial is statistically indistinguishable from it ($\Delta\mathrm{AIC} = +0.8$). None of the curvature models is preferred. The open-box (break) model ($\Delta\mathrm{AIC} = +1.9$) places its break beyond the observed band ($\nuturn{} \approx 10$~GHz observed), i.e. \emph{no} break within the data; the closed-box CI (curved) model, whose curvature sets in inside the band, is disfavoured ($\Delta\mathrm{AIC} = +3.7$). The agnostic two-free-index broken power law achieves the lowest $\chi^2$ but is penalised for its two extra parameters ($\Delta\mathrm{AIC} = +4.3$); it retains a canonical low-frequency slope ($\alpha_\mathrm{lo} \approx -0.79$) and places a poorly localised break at $\nuturn{} \approx 8$~GHz with a weakly constrained high-frequency index ($\alpha_\mathrm{hi} = -1.4^{+0.7}_{-1.0}$). The data therefore do not require any spectral break. We verified that this ranking is unchanged if the thermal term is instead fixed to the SFR-based free-free prediction.

\begin{table}
\centering
\caption{Radio SED model comparison for J0749+33. The thermal amplitude \sth{} is left free (flat prior) in all rows, consistent with the fiducial fit; $k$ is the total number of free parameters (including \sth{}). $\Delta$AIC and $\Delta$BIC are quoted relative to the best (lowest) model. Break frequencies are in observed-frame.}
\label{table: bayes sed comparison}
\renewcommand{\arraystretch}{1.3}
\small
\setlength{\tabcolsep}{4pt}
\begin{tabular}{lcccc}

\hline
Model & $k$ & $\chi^2$/dof & $\Delta$AIC & $\Delta$BIC \\
\hline \hline 
Single PL, \alphanth{}$=-0.8$ (fixed)         & 2 & $5.6/4$ & $0.0$  & $0.0$  \\
Single PL, \alphanth{} free (fiducial)        & 3 & $5.1/3$ & $+0.8$ & $+0.7$ \\
Break (open-box CI)                           & 3 & $5.7/3$ & $+1.9$ & $+1.9$ \\
Curved (closed-box CI)                        & 3 & $8.4/3$ & $+3.7$ & $+3.7$ \\
Broken PL, two free indices                   & 5 & $3.7/1$ & $+4.3$ & $+4.2$ \\
\hline
\end{tabular}

\hbox{Notes.\ Differences of $\lesssim 2$ are not significant; the single}
\hbox{power law is preferred on parsimony. Best-fit (flat-thermal):}
\hbox{break $\nuturn{}\simeq10$~GHz; two-index broken PL}
\hbox{$\alpha_\mathrm{lo}\simeq-0.79$, $\alpha_\mathrm{hi}\simeq-1.4$, $\nuturn{}\simeq8$~GHz.}
\end{table}

\begin{table}
\centering
\caption{Free parameters and priors for the Bayesian \rcsed{} fits of J0749+33. All models are fit to the six detections (\lofar{}, \gmrt{} $0.40$~GHz, legacy GMRT $0.617$~GHz, \gmrt{} $1.25$~GHz, \vla{} C and X), with the \vlass{} non-detection included as an upper limit.}
\label{table: bayes fitting}
\renewcommand{\arraystretch}{1.3}
\small
\setlength{\tabcolsep}{4pt}
\begin{tabular}{lccc}
\hline
\rcsed{} model & \alphanth{} (or $\alpha_\mathrm{lo}$) & $\alpha_\mathrm{hi}$ & \nuturn{} (GHz) \\
\hline \hline
Single PL, \alphanth{} free (fiducial) & $[-3.0,-0.1]$ & \nodata & \nodata \\
Single PL, \alphanth{} fixed           & $-0.8$        & \nodata & \nodata \\
Curved (closed-box CI)                 & $-0.8$        & \nodata & $[0.3,15]$ \\
Break (open-box CI)                    & $-0.8$        & \nodata & $[0.3,15]$ \\
Broken PL, two free indices            & $[-1.5,0.5]$  & $[-3.0,0.5]$ & $[0.3,12]$ \\
\hline
\end{tabular}

\vspace{2pt}
\begin{minipage}{\columnwidth}
\small Notes. Ranges in brackets are uniform priors; single values are fixed. In every model \sth{} and \snth{} have uniform priors over $[10^{-6},2000]$ and $[10^{-6},5000]~\mu$Jy, respectively. Frequencies are in observed-frame.
\end{minipage}
\end{table}

\begin{figure}
\centering
\includegraphics[width=\columnwidth]{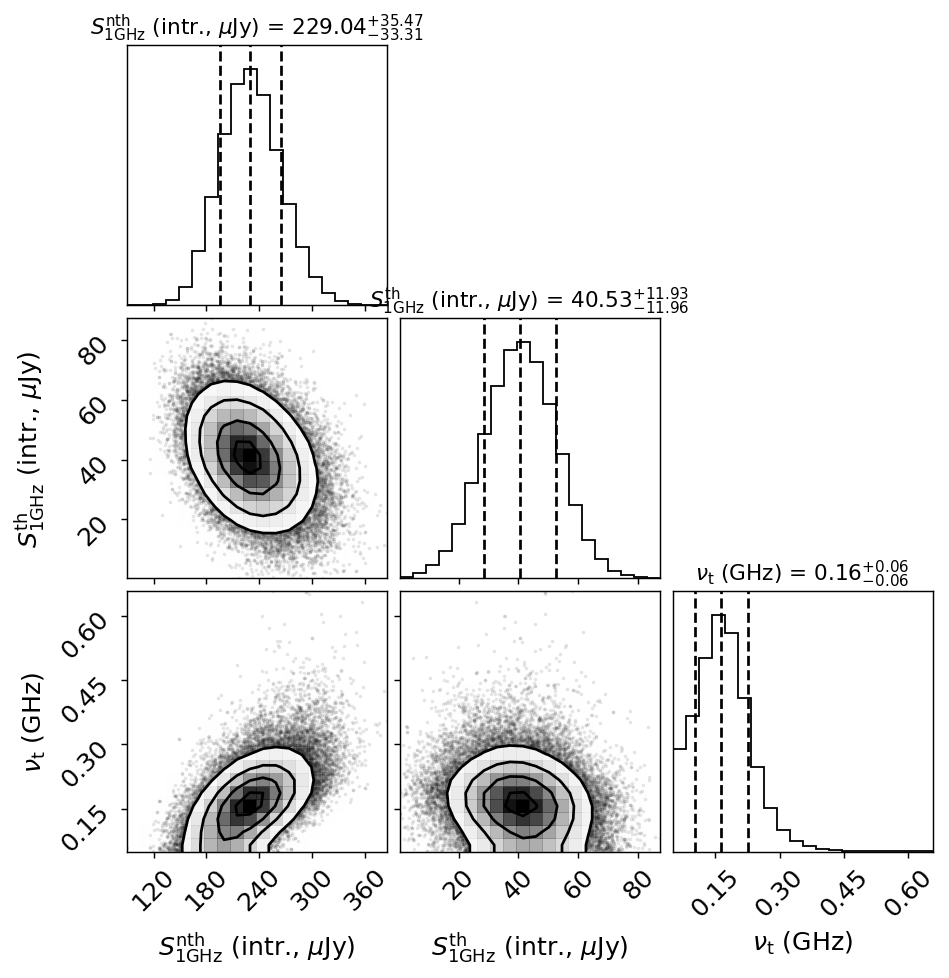}
\caption{Posterior distribution for the free-free absorption (FFA) model of J0926+44 (Section \ref{sec: J0926 sed}): non-thermal amplitude $A$, thermal amplitude $B$, and turnover frequency $\nuturn{}$ (GHz), with a Gaussian prior on the thermal amplitude from the SFR-based free-free calibration. Contours and dashed lines mark the $16$th, $50$th, and $84$th percentiles.}
\label{fig: J0926 corner}
\end{figure}


\bibliography{references}{}
\bibliographystyle{aasjournalv7}



\end{document}